\documentclass[11pt]{amsart}
\usepackage[T1]{fontenc}
\usepackage{lmodern,microtype}
\usepackage{mathtools}
\usepackage{tikz-cd}
\usepackage[backend=bibtex,style=alphabetic,maxbibnames=99,sorting=nyt]{biblatex}
\DeclareFieldFormat{postnote}{#1}
\definecolor{urlblue}{HTML}{416C99}
\usepackage[colorlinks,allcolors=black,urlcolor=urlblue]{hyperref}
\usepackage{mleftright}
\usepackage{enumitem}
\usepackage{aliascnt}
\usepackage[capitalise]{cleveref}

\theoremstyle{plain}
\newtheorem{theorem}{Theorem}[section]

\newcommand{\newsharedtheorem}[2]{%
  \newaliascnt{#1}{theorem}%
  \newtheorem{#1}[#1]{#2}%
  \aliascntresetthe{#1}}
\newsharedtheorem{lemma}{Lemma}
\newsharedtheorem{corollary}{Corollary}
\newsharedtheorem{definition}{Definition}
\theoremstyle{remark}
\newsharedtheorem{remark}{Remark}

\DeclareMathOperator{\idf}{id}
\DeclareMathOperator{\const}{const}
\DeclareMathOperator{\pr}{pr}
\DeclareMathOperator{\hasHSpace}{\mathsf{hasHSpace}}
\newcommand{\U}{\mathcal{U}}
\newcommand{\lN}{\mleft\lVert}
\newcommand{\rN}{\mright\rVert}

\title[An $H$-space structure on $S^7$]{An $H$-space structure on $S^7$\\
  in homotopy type theory}
\author{Perry Hart}
\address{Institute for Computer-Aided Reasoning in Mathematics}
\email{perryh@andrew.cmu.edu}

\begin{document}

\date{\today}

\thanks{This project was in part supported by DARPA's Exponentiating Mathematics (expMath) program (HR0011262E019), including credits donated by OpenAI. We thank Emily Riehl for bringing us onto expMath and for sharing her experience with autoformalization in agda-unimath. We also thank Egbert Rijke for helpful discussions on earlier attempts at completing the $H$-space on $S^7$}

\begin{abstract}
We describe a successful autoformalization of an untruncated $H$-space structure on $S^7$ in the setting of agda-unimath, a major library of formal proofs in homotopy type theory.
\end{abstract}

\maketitle

\section{Introduction}

An \emph{$H$-space} on a pointed homotopy type $\mleft(X,x_0\mright)$ consists of a multiplication operation $\mu : X \times X \to X$ together with homotopies $\mu({-},x_0) \sim \idf_X$ and $\mu(x_0, {-}) \sim \idf_X$. In classical homotopy theory, Adams famously proved that the $n$-sphere $S^n$ has an $H$-space structure if and only if $n \in \mleft\{0,1,3,7\mright\}$. In a remarkable recent development, Yang released a Cubical Agda formalization of this theorem formulated in homotopy type theory (HoTT)~\cite{YangHSp}. This formulation, however, is about the \emph{mere} existence of $H$-space structures. In particular, Yang produces an element of $\lN{\hasHSpace\mleft(S^7\mright)}\rN_{-1}$.
While the cases of $S^0$, $S^1$, and $S^3$ have long been settled, an untruncated $H$-space on $S^7$ has, to our knowledge, eluded human efforts.

The present note (written by hand) reports on an AI-generated formal proof, carried out in Book HoTT~\cite{HoTTBook}, of the following theorem.
\begin{theorem}[{\cite[\href{https://github.com/PHart3/H-Space-S7/blob/v1.0.0/agda-unimath/src/synthetic-homotopy-theory/h-space-7-sphere.lagda.md?plain=1\#L62}{$H$-space on $S^7$}]{AgdaForm}}]\label{thm:main}
In HoTT, $S^7$ has an (untruncated) $H$-space structure, with its canonical basepoint.
\end{theorem}
\noindent We assume familiarity with synthetic homotopy theory throughout.

To give our agents a framework for building the desired $H$-space, we developed an initial strategy based on the Cayley--Dickson (CD) construction due to Buchholtz and Rijke~\cite[Definition 4.8]{BR18}, which they used to supply an $H$-space on $S^3$ in HoTT. The CD construction implies that $S^3 \ast S^3$ has an $H$-space structure as soon as the following two conditions are met:
\begin{enumerate}
\item Denoting the basepoint of $S^3$ by $1$, $\mleft(S^3, 1\mright)$ has an associative $H$-space structure, with multiplication written as $xy$ for $x,y : S^3$.
\item The \emph{imaginaroid} laws hold: for all $x, y : S^3$,
\[
x\mleft(-y\mright) = -\mleft(xy\mright) \qquad xx^{\ast} = 1 \qquad \mleft(xy\mright)^{\ast}=y^{\ast}x^{\ast}
\]  where $- : S^3 \to S^3$ is defined as the antipodal map and $\mleft({-}\mright)^{\ast}$, called \emph{conjugation}, as the suspension of the antipodal map on $S^2$. 
\end{enumerate}
Since $S^7 \simeq_{\ast} S^3 \ast S^3$, the CD construction reduces the goal to finding \emph{any} associative $H$-space on $\mleft(S^3,1\mright)$ satisfying the imaginaroid laws. Furthermore, once condition (i) holds, it is relatively easy to check that condition (ii) does too via the Eckmann--Hilton argument~\cite[\href{https://github.com/PHart3/H-Space-S7/blob/v1.0.0/agda-unimath/src/synthetic-homotopy-theory/cayley-dickson-imaginaroid-2-sphere.lagda.md?plain=1\#L126}{imaginaroid laws}]{AgdaForm}.
Thus, we have reduced the goal to finding any associative $H$-space on $S^3$. Unfortunately, the Buchholtz--Rijke $H$-space on $S^3$ is not known to be associative, and formally proving it by brute-force induction on $S^3$---the only strategy that the author is aware of---appears to be intractable for both GPT and Claude.\footnote{In Agda, the obstacle is the heavy burden, unrelated to memory usage, on the type-checker. We leave checking that the Buchholtz--Rijke $H$-space on $S^3$ is associative as an open problem.} (As we'll see, their $H$-space on $S^3$ still turns out to be useful for our AI-generated solution.)

At this stage, we directed OpenAI's Astra-6.3 (on high reasoning) to produce an associative $H$-space on $S^3$ from scratch. We knew that, in principle, such a structure was available in HoTT because of another remarkable recent development by Yang: an (untruncated) delooping of $S^3$ in Cubical Agda~\cite{Yang26}. Nonetheless, we did not want our agent to form such a delooping, which endows $S^3$ with an $A_{\infty}$-structure, just to get an associative $H$-space on it. Not only would such a detour be conceptually wasteful, it would be ill-suited for agda-unimath~\cite{AgdaUM}, our target library, whose support for higher inductive types (HITs) is based entirely on postulated universal properties for pushouts and truncations.\footnote{The type system implemented by agda-unimath is essentially Book HoTT except that $\beta$-rules for HITs on points are typal rather than definitional.} For example, crucial to Yang's delooping is the localization HIT~\cite{RSS20}, which lacks, to our knowledge, a description purely in terms of pushouts. Also, it is plausible that without the native computational support for HITs provided by Cubical Agda, Yang's delooping would be far less feasible to formalize.

For these reasons, we prompted Astra-6.3 to extract from Yang's delooping argument just enough machinery to form an associative $H$-space. Further, we told it to avoid brute-force inductions on HITs of dimension three or higher, which would be impractical to perform in agda-unimath. After a few rounds of interactive refinement, it produced a satisfactory proof sketch~\cite[\href{https://github.com/PHart3/H-Space-S7/blob/v1.0.0/proofs/DifferenceArgument.md}{proof sketch}]{AgdaForm}: one that (a) was detailed enough for a separate agent (Anthropic's Fable-5.2) to generate a complete formalization plan and (b) relied only on machinery that would be feasible in agda-unimath. The central tool that Astra-6.3 took from Yang was the notion of \emph{local} types~\cite{CORS20}, which provides a method for building a well-behaved multiplication on $S^3$.

With the overall proof worked out on paper~\cite[\href{https://github.com/PHart3/H-Space-S7/tree/v1.0.0/proofs/ProofOutline.md}{proof outline}]{AgdaForm}, we steered Fable-5.2 (with medium effort) to formalize the entire $H$-space construction on $S^7$. We had it generate a dependency graph for the project based on the paper proof~\cite[\href{https://github.com/PHart3/H-Space-S7/blob/v1.0.0/DAG.md}{DAG}]{AgdaForm}, including Astra's proof sketch of the associative $H$-space on $S^3$. We then had Fable-5.2 work through the nodes sorted topologically (see~\cite[\href{https://github.com/PHart3/H-Space-S7/blob/v1.0.0/prompt.txt}{prompt}]{AgdaForm}), letting it run autonomously in goal mode through each layer of nodes. In one instance, Fable-5.2 stopped early because it found the relevant part of Astra's proof sketch insufficiently detailed. At this point, we asked Fable-5.2 which other remaining parts of the sketch it found unclear and prompted Astra-6.3 to expand on the sketch accordingly (see~\cite[\href{https://github.com/PHart3/H-Space-S7/tree/v1.0.0/proofs/questions}{questions}]{AgdaForm}). Afterward, Fable-5.2 understood the proof sketch without issue.

In the rest of this note, we summarize the associative $H$-space on $S^3$ that our agents discovered and formalized. We focus on the conceptual shape that this construction takes, leaving aside ad hoc algebraic computations.

\subsection*{Agda code}

The formalization, along with the infrastructure used to guide Claude, is publicly available at~\cite{AgdaForm}. Within this repo, we embedded a fork of agda-unimath as the Git subtree \texttt{agda-unimath}, where we directed Claude to build the $H$-space on $S^7$. The mechanized $H$-space fits completely within the standard rules of agda-unimath. In particular, it uses no new postulates or flags. On an ordinary Ubuntu machine with 16 GB of RAM, Agda 2.8.0 type-checks the final construction in about 11 minutes.

\section{\texorpdfstring{An associative $H$-space on $S^3$}{An associative H-space on S³}}\label{sec:diff}

We (as messengers for the agents) sketch the missing ingredient for \cref{thm:main}: an associative $H$-space on $S^3$. To this end, Astra-6.3 saw that it was sufficient to build a \emph{difference operation} on $S^3$.
\begin{definition} \label{def:diffop}
Let $X$ be a connected type with a point $e$. We say that
$D:X\to X\to X$ is a \emph{difference operation} on $X$ if we have paths
\begin{align}
&  D(e,y) = y \label{eq:law1}
 \\ & D(x,x) = e \label{eq:law2}
 \\ & D\mleft(D(x,y),D(x,z)\mright) = D(y,z) \label{eq:law3}
\end{align}
\end{definition}

\begin{lemma}[{\cite[\href{https://github.com/PHart3/H-Space-S7/blob/v1.0.0/agda-unimath/src/structured-types/difference-operations.lagda.md}{multiplication from a difference operation}]{AgdaForm}}]\label{lem:diff}
If $\mleft(X,e\mright)$ has a difference operation, then it has an associative $H$-space structure.
\end{lemma}
\begin{proof}
Straightforward.
\end{proof}

\noindent In fact, such an operation is equivalent to a group operation, behaving like $\mleft(x,y\mright) \mapsto x^{-1}y$. So, it may seem that Astra-6.3 tried for a stronger goal than necessary. The CD construction, however, forces conjugation to act as an inverse map. Hence building an $H$-group is unavoidable under our strategy.

We build a difference operation on $S^3$ in two major steps. First, we characterize $S^3$ as a pullback of a cospan of \emph{local} types, in the sense of~\cite{CORS20}. Second, we combine this pullback with the \emph{Seifert types} of~\cite{Yang26} to get a tractable description of the type of binary operations on $S^3$. We use this description to form the desired difference operation.

The first step centers on the following notion of locality (see~\cite[Lemma~4.2]{CORS20}).
\begin{definition}\label{def:mlocal}
Let $Z$ be a type. For all integers $m \geq 1$, we say that $Z$ is \emph{$m$-local} if for every $z:Z$, the mapping $q \mapsto q^m$---which we call \emph{$m$-fold concatenation}---defines an equivalence $\Omega(Z,z) \xrightarrow{\simeq} \Omega(Z,z)$.
\end{definition}
 
To get the local types we need, we turn to the \emph{degree-$m$} map $\deg_m : S^3\to_{\ast}S^3$: the double suspension of the map $S^1 \to_{\ast} S^1$ defined by sending an element to its $m$-fold product under the circle's $H$-space operation (see~\cite[\S4]{CORS20}). Let $T_m$ be the sequential colimit of
\[
 S^3\xrightarrow{\deg_m}S^3\xrightarrow{\deg_m}S^3\xrightarrow{\deg_m}\cdots
\]
and let $\eta_m:S^3\to T_m$ be the first inclusion into the colimit.

\begin{lemma}\label{lem:locallem}
The following statements hold:
\begin{enumerate}[label=(\roman*),ref=\thetheorem(\roman*)]
\item\label[lemma]{it:Tk} $T_k$ is $k$-local for each $k = 2,3,6$~\cite[\href{https://github.com/PHart3/H-Space-S7/blob/v1.0.0/agda-unimath/src/synthetic-homotopy-theory/telescopes-degree-maps-3-sphere.lagda.md?plain=1\#L115}{locality of $T_k$}]{AgdaForm}.
\item\label[lemma]{it:T6} $T_6$ is also $2$-local and $3$-local~\cite[\href{https://github.com/PHart3/H-Space-S7/blob/v1.0.0/agda-unimath/src/synthetic-homotopy-theory/telescopes-degree-maps-3-sphere.lagda.md?plain=1\#L134}{locality of $T_6$}]{AgdaForm}.
\end{enumerate}
\end{lemma}
\begin{proof}
We prove property (i) in three steps.

\emph{Step 1: $\Omega\mleft(\deg_k\mright)(q)=q^k$ for all $q:\Omega S^3$.} Endow $\mleft(S^3,1\mright)$ with any $H$-space multiplication $\mu$, which we already have by~\cite{BR18}. Let $P_k : S^3 \to_{\ast} S^3$ be the $k$-th power map, with a fixed bracketing, under $\mu$. For each $n\geq 1$, the induced multiplication $\Omega^n\mu$ agrees with loop concatenation by the Eckmann--Hilton argument, as in the proof of~\cite[Proposition~4.3]{CORS20}. Thus, we have a homotopy $\alpha_n : \Omega^n{P_k} \sim C_{n,k}$ where $C_{n,k}$ denotes $k$-fold concatenation on $\Omega^n{S^3}$.
Now, recall the equivalence
\[
\Lambda : \mleft(S^3\to_{\ast} S^3\mright)
\simeq \mleft(\mathbf{2}\to_{\ast}\Omega^3{S^3}\mright)
\simeq \Omega^3{S^3}
\] For all $f: S^3 \to_{\ast} S^3$, naturality of the suspension--loop adjunction yields both $\Lambda\mleft(f\circ\deg_k\mright) = \Lambda(f)^k$ and
$\Lambda\mleft(P_k\circ f\mright) = \Omega^3{P_k}\mleft(\Lambda(f)\mright)$. Further, $\Omega^3{P_k}\mleft(\Lambda(f)\mright) = \Lambda(f)^k$  by $\alpha_3$.
As $\Lambda$ is an equivalence, it follows that $\deg_k \sim_{\ast} P_k$, and thus $\Omega\mleft(\deg_k\mright)(q) = q^k$ by $\alpha_1$.

\emph{Step 2: $\Omega T_k$ is $k$-local.} Since sequential colimits commute with loop spaces~\cite[Corollary~7.5]{SvDR20}, we see from Step 1 that $\Omega T_k$ is the colimit of $\Omega{S^3}\xrightarrow{C_{1,k}}\Omega{S^3}\xrightarrow{C_{1,k}} \Omega{S^3} \xrightarrow{C_{1,k}}\cdots$. We can prove that this colimit is $k$-local by passing to a cofinal subsequence and then applying~\cite[Theorem~4.20]{CORS20} to it.

\emph{Step 3: $T_k$ is $k$-local.} By~\cite[Corollary~7.7]{SvDR20}, $T_k$ is simply connected, so it suffices to prove that $\Omega$ applied to $k$-fold concatenation on $\Omega T_k$ is an equivalence. By another instance of Eckmann--Hilton, this map is homotopic to $k$-fold concatenation on $\Omega^2 T_k$, which is an equivalence by Step 2.

Finally, property (ii) follows easily from (i).
\end{proof}

The difference operation is not built on $S^3$ directly. Rather, it requires first decomposing $S^3$ into a pullback of $m$-local types. To do so, we notice that by \cref{it:T6} together with the universal property of colimits, we have a cospan $T_3 \rightarrow T_6 \leftarrow T_2$.

\begin{theorem}[{\cite[\href{https://github.com/PHart3/H-Space-S7/blob/v1.0.0/agda-unimath/src/synthetic-homotopy-theory/fracture-square-telescopes-degree-maps-3-sphere.lagda.md?plain=1\#L197}{fracture square}]{AgdaForm}}]\label{thm:fracture}
The square
\[
\begin{tikzcd}
 S^3 \arrow[r,"\eta_2"]\arrow[d,"\eta_3"']
   & T_2\arrow[d]\\
 T_3\arrow[r] & T_6
\end{tikzcd}
\] is a pullback.
\end{theorem}
\begin{proof}[Proof idea]
Similar to~\cite[Theorem~5.4]{Sco20}. 
\end{proof}

Once we define the multiplication on $S^3$, we will check~\eqref{eq:law3} by temporarily extending the operation to $T_3$. To extend it in this way, we relate~\cref{def:mlocal} to another notion of locality:

\begin{lemma}[{\cite[\href{https://github.com/PHart3/H-Space-S7/blob/v1.0.0/agda-unimath/src/synthetic-homotopy-theory/telescopes-degree-maps-3-sphere.lagda.md?plain=1\#L145}{$\eta_m$-local}]{AgdaForm}}]\label{lem:extend}
For each $m\geq 1$, if $Z$ is $m$-local, then it is \emph{$\eta_m$-local}~\cite[Definition~2.1]{RSS20}, i.e., precomposition with $\eta_m$ defines an equivalence $\mleft(T_m\to Z\mright) \xrightarrow{\simeq} \mleft(S^3\to Z\mright)$.
\end{lemma}
\begin{proof}
Let $Z$ be $m$-local. By the universal property of sequential colimits, $T_m\to Z$ is the limit of the tower
\[
\cdots \xrightarrow{\deg_m^{\ast}} \mleft(S^3\to Z\mright)\xrightarrow{\deg_m^{\ast}} \mleft(S^3\to Z\mright)\xrightarrow{\deg_m^{\ast}} \mleft(S^3\to Z\mright)
\]
and $\eta_m^{\ast}$ is the projection onto the final type. Such a projection is an equivalence as soon as each arrow in the sequential diagram is, so it suffices to prove that $\deg_m^{\ast}$ is an equivalence. As $\deg_m$ is pointed, $\deg_m^{\ast}$ commutes with the evaluation-at-$1$ map $\mleft(S^3\to Z\mright)\to Z$, whose fiber over $z : Z$ is the type of pointed maps $S^3 \to_{\ast} \mleft(Z, z\mright)$. Hence it suffices to check that $\deg_m^{\ast}$ is an equivalence on pointed maps $\mleft(S^3 \to_{\ast} \mleft(Z, z\mright)\mright)$ for every $z:Z$. As in~\cite[Lemma~4.2]{CORS20}, this follows from the naturality square
\[\begin{tikzcd}
	{\mleft(S^3 \to_{\ast} \mleft(Z,z\mright)\mright)} & {\Omega^3\mleft(Z,z\mright)} \\
	{\mleft(S^3 \to_{\ast} \mleft(Z,z\mright)\mright)} & {\Omega^3\mleft(Z,z\mright)}
	\arrow["\simeq", from=1-1, to=1-2]
	\arrow["{\deg_m^{\ast}}"', from=1-1, to=2-1]
	\arrow["{\textit{$m$-fold concat.}}", from=1-2, to=2-2]
	\arrow["\simeq"', from=2-1, to=2-2]
\end{tikzcd}\]
where the right arrow is an equivalence because $Z$ is $m$-local.
\end{proof}

We now turn to the second major step, which directly extracts machinery developed by Yang to deloop $S^3$~\cite[\S2]{Yang26}. We take the next theorem---whose proof involves intricate computations of homotopy and cohomology groups---largely as a black box (checked in Agda). We do, however, provide a sense of the constructions involved and of how we avoided much of Yang's delooping machinery.

\begin{theorem}\label{thm:families}
We have the following data~\cite[\href{https://github.com/PHart3/H-Space-S7/blob/v1.0.0/agda-unimath/src/synthetic-homotopy-theory/2-truncation-real-projective-plane.lagda.md?plain=1\#L54}{family $A_2$} and \href{https://github.com/PHart3/H-Space-S7/blob/v1.0.0/agda-unimath/src/synthetic-homotopy-theory/pushout-truncations-real-projective-plane-finite-seifert-type-2-3-4.lagda.md?plain=1\#L224}{family $A_3$}]{AgdaForm}:
\begin{itemize}
\item types $Q_2$ and $Q_3$ together with respective type families $A_2$ and $A_3$ over them
\item a map $\rho : Q_2\to Q_3$ together with an equivalence $\xi_u : A_2(u)\simeq A_3(\rho(u))$ for each $u:Q_2$
\item a point $u_0:Q_2$ together with an equivalence $\zeta : S^3 \simeq A_2(u_0)$.
\end{itemize}
Further, letting $E_m\coloneqq\sum_{u:Q_m}A_m(u)$ for $m\in\mleft\{2,3\mright\}$, the following statements hold:
\begin{enumerate}[label=(\roman*),ref=\thetheorem(\roman*)]
\item\label[theorem]{it:null-full} Every function from $E_3$ into a $1$-type is null-homotopic, i.e., homotopic to a constant map~\cite[\href{https://github.com/PHart3/H-Space-S7/blob/v1.0.0/agda-unimath/src/synthetic-homotopy-theory/maps-pushout-truncations-real-projective-plane-finite-seifert-type-2-3-4-into-power-local-types.lagda.md?plain=1\#L73}{maps from $E_3$ into $1$-types}]{AgdaForm}.
\item\label[theorem]{it:ev-full} For every $m$-local type $Z$, evaluation at the basepoint defines an equivalence $\mleft(E_m\to Z\mright) \xrightarrow{\simeq} Z$~\cite[\href{https://github.com/PHart3/H-Space-S7/blob/v1.0.0/agda-unimath/src/synthetic-homotopy-theory/2-truncation-real-projective-plane.lagda.md?plain=1\#L136}{evaluation on $E_2$} and \href{https://github.com/PHart3/H-Space-S7/blob/v1.0.0/agda-unimath/src/synthetic-homotopy-theory/maps-pushout-truncations-real-projective-plane-finite-seifert-type-2-3-4-into-power-local-types.lagda.md?plain=1\#L137}{evaluation on $E_3$}]{AgdaForm}.
Here, $E_2$'s basepoint is $e_2\coloneqq \mleft(u_0,\zeta(1)\mright)$, and $E_3$'s basepoint $e_3$ is defined as the image of $e_2$ under the map $\sigma : E_2\to E_3$ induced by $\rho$ and $\xi$.
\end{enumerate}
\end{theorem}
\begin{proof}[Proof sketch]
The construction of the data follows Yang's, based on \emph{Seifert types}~\cite[Definition~2.1]{Yang26}: pushouts of spans of the form
\[\begin{tikzcd}[column sep=small]
	{\mleft(S^1\vee S^1\mright) \times S^1} & {\coprod_{i=1}^3 \mleft(S^1\times S^1\mright)} & {\coprod_{i=1}^3 S^1}
	\arrow[from=1-2, to=1-1]
	\arrow[from=1-2, to=1-3]
\end{tikzcd}\] (These are so named because they have the homotopy types of the classical \emph{Seifert fiber spaces}.) In particular, the total space $E_3$ is equivalent to the pushout of a span 
\[ \label{eq:family-span}
  \begin{tikzcd}
	{\mathbb{R}P^2} & {M_1} & {M_2}
	\arrow[from=1-2, to=1-1]
	\arrow[from=1-2, to=1-3]
\end{tikzcd}
  \tag{$\textsf{Seif-span}$}
\]
where $M_1$ and $M_2$ are Seifert types~\cite[\href{https://github.com/PHart3/H-Space-S7/blob/v1.0.0/agda-unimath/src/synthetic-homotopy-theory/pushout-truncations-real-projective-plane-finite-seifert-type-2-3-4.lagda.md?plain=1\#L379}{$E_3$ as a pushout}]{AgdaForm}.

To illustrate the difference between Yang's methods and ours, we just explain, in five steps, the proof of \cref{it:ev-full} for $m \equiv 3$. The argument we use mirrors classical obstruction theory, where obstructions to a null-homotopy of a map $f:E_3\to Z$ lie in higher cohomology $H^k(E_3;\pi_k Z)$~\cite[\S4.3]{Hat02}.

\emph{Step 1: Vanishing cohomology.}  By repeated use of the Mayer--Vietoris sequence~\cite[\S4.5]{Cav15}, we can show that if $A$ is an abelian group on which multiplication by $3$ is invertible, then the cohomology group $H^k(E_3;A) \coloneqq \lN E_3\to K(A,k)\rN_0$ is trivial for each $k=2,3,4$~\cite[\href{https://github.com/PHart3/H-Space-S7/blob/v1.0.0/agda-unimath/src/synthetic-homotopy-theory/maps-pushout-truncations-real-projective-plane-finite-seifert-type-2-3-4-into-power-local-types.lagda.md?plain=1\#L105}{cohomology of $E_3$}]{AgdaForm}. This direct calculation is where we depart from Yang's approach. Yang proves the stronger claim that $E_3$ is merely equivalent to the Moore space $M\mleft(\mathbb{Z}/3,3\mright)$~\cite[\S3]{Yang26} (whose cohomology with coefficients in $A$ is $\ker\mleft(3 : A \to A\mright)$ in degree $3$ and $A/3A$ in degree $4$). The proof of this claim, however, relies on the cellular Hurewicz theorem~\cite[Theorem~45]{LP26}. Although this theorem is fully developed in Cubical Agda, it would, in our opinion, be a far greater burden on agda-unimath than the Mayer--Vietoris sequence, which has a highly tractable construction inside Book HoTT.

\emph{Step 2: Projectivity of $E_3$~\cite[\href{https://github.com/PHart3/H-Space-S7/blob/v1.0.0/agda-unimath/src/synthetic-homotopy-theory/projectivity-of-pushout-real-projective-plane-finite-seifert-type-2-3-4-for-connected-types.lagda.md?plain=1\#L114}{projectivity of $E_3$}]{AgdaForm}.} For each truncation level $n\geq {-1}$, we say that a type $X$ is \emph{projective for $n$-connected types} if every family of $n$-connected types over $X$ merely has a section. By the induction principle for pushouts, it isn't hard to prove that for $n \geq 0$, a pushout $X \sqcup_Y X'$ is projective for $n$-connected types once $X$ and $X'$ are and $Y$ is projective for $\mleft(n-1\mright)$-connected types~\cite[\href{https://github.com/PHart3/H-Space-S7/blob/v1.0.0/agda-unimath/src/synthetic-homotopy-theory/projectivity-of-pushouts-for-connected-types.lagda.md?plain=1\#L59}{projectivity of pushouts}]{AgdaForm}. We can apply this fact repeatedly---starting with projectivity of finite sets for $\mleft(-1\mright)$-connected types---to deduce from~\eqref{eq:family-span} that $E_3$ is projective for $3$-connected types.  

\smallskip

With these first two steps, we are ready to prove that evaluation on $E_3$ is an equivalence. Let $Z$ be a $3$-local type and let $f: E_3 \to Z$.

\smallskip

\emph{Step 3: $\lvert{-}\rvert_k\circ f$ is merely null-homotopic for $1\leq k\leq 4$.} We induct on $k$. The base case follows immediately from \cref{it:null-full} (whose proof is omitted here). Let $k>1$ and assume that $\lvert{-}\rvert_{k-1}\circ f$ is merely null-homotopic. As we are proving a proposition, we may assume that it's null-homotopic. Then $\lvert{-}\rvert_k\circ f$ lifts to a fiber of the truncation map $\lN Z\rN_k \to \lN Z\rN_{k-1}$. This fiber is a $\mleft(k-1\mright)$-connected $k$-type, hence equivalent to $K(A,k)$ with $A \coloneqq \pi_k(Z,f(e_3))$. Also, multiplication by $3$ on $A$ is invertible because $Z$ is $3$-local. Hence $H^k(E_3;A)$ vanishes by Step 1, so the lift of $\lvert{-}\rvert_k\circ f$ is merely null-homotopic, which completes the induction step.

\emph{Step 4: $f$ is merely null-homotopic.} By Step 3, we may assume that we have a path $\chi_w : \lvert f(w)\rvert_4=\lvert f(e_3)\rvert_4$ for each $w:E_3$. The canonical map  $\mleft(f(w)=f(e_3)\mright) \to
  \mleft(\lvert f(w)\rvert_4=\lvert f(e_3)\rvert_4\mright)$
is basically the $3$-truncation map, so its fiber over each $\chi_w$ is $3$-connected. By Step 2, we may assume that this family of fibers has a section, which yields a homotopy $f \sim \const_{f(e_3)}$.

\emph{Step 5: Evaluation at $e_3$ is an equivalence.} Consider the map
\[
  E_3 \longrightarrow \mleft(\mleft(E_3\to Z\mright)\to Z\mright)
  \qquad w \longmapsto \mleft(g\mapsto g(w)\mright)
\]
The codomain here is $3$-local because $Z$ is $3$-local, so we can apply Step 4 to get a path $g(w)=g(e_3)$ for all $w : E_3$ and $g : E_3 \to Z$. It follows that $\const$ is inverse to evaluation at $e_3$.
\end{proof}

Next, we extend \cref{it:ev-full} to the following induction principle.
\begin{lemma}\label{lem:indE}
Let $\U$ be a universe and $B:E_3\to\U$. Let $B_3\coloneqq B$ and $B_2\coloneqq B\circ\sigma$. For $m\in \mleft\{2,3\mright\}$, if $B(e_3)$ is $m$-local,
then evaluation $s \mapsto s(e_m)$ defines an equivalence $\mleft(\prod_{x:E_m} B_m(x)\mright) \xrightarrow{\simeq} B(e_3)$.
\end{lemma}
\begin{proof}
It's enough to show that $B_m$ is homotopic to the constant
family at $Y\coloneqq B(e_3)$ as this family is covered by \cref{it:ev-full}. Consider the fiber of $\lvert{-}\rvert_1:\U \to \lN\U\rN_1$ over $\lvert Y\rvert_1$, i.e., $V \coloneqq \sum_{X:\U} \lvert X \rvert_1=\lvert Y \rvert_1$,
pointed at $v \coloneqq \mleft(Y,\mathsf{refl}\mright)$.
By \cref{it:null-full}, the composite $E_3 \xrightarrow{B} \U \xrightarrow{\lvert{-}\rvert_1} \lN{\U}\rN_1$ is homotopic to $\const_{\lvert Y\rvert_1}$.
Thus, $B$ lifts to $\widetilde{B} : E_3\to V$, and $\widetilde{B} \circ \sigma$ lifts $B_2$.

We claim that $V$ is $m$-local. Since $V$ is simply connected, it suffices
to check that $m$-fold concatenation on $\Omega^2(V,v)$ is an equivalence,
as in Step~3 of \cref{lem:locallem}. We have a chain of equivalences:
\[
  \Omega^2\mleft(V,v\mright) \ \simeq \ \Omega^2\mleft(\U,Y\mright) \ \simeq \ \mleft(\idf_Y=\idf_Y\mright) \ \simeq \ \prod_{y:Y}\mleft(y=y\mright)
\]
This composite takes concatenation to pointwise concatenation. Since $Y$ is $m$-local, $m$-fold concatenation
is an equivalence on each identity type $y=y$ and hence on $\Omega^2(V,v)$.

\Cref{it:ev-full} now implies that the lift of $B_m$ is homotopic to $\const_{\widetilde{B}(e_3)}$. Projecting to $\U$ finishes the proof.
\end{proof}

Let $n \in \mleft\{0,1,2\mright\}$ and (suppressing the parameter $n$) define 
\[
W_m \coloneqq \sum_{\mleft(u,x\mright):E_m}A_m(u)^n
\] for
$m\in\mleft\{2,3\mright\}$, where $\mleft({-}\mright)^n$ denotes the $n$-fold product. Define $\iota : \mleft(S^3\mright)^n \to W_2$ as the inclusion of the fiber over $e_2$. In addition, define $\tau : W_2 \to W_3$ as the map induced by $\sigma$, which sends the point $\mleft(\mleft(u,x\mright), y_1, \ldots, y_n\mright)$ to $\mleft(\sigma(u,x), \pr_2(\sigma(u, y_1)), \ldots, \pr_2(\sigma(u,y_n))  \mright)$.
\begin{definition}
A \emph{compatible pair} consists of functions $s:W_2\to S^3$ and $t:W_3\to T_3$ along with a commuting square
\[\begin{tikzcd}
	{W_2} & {W_3} \\
	{S^3} & {T_3}
	\arrow["\tau", from=1-1, to=1-2]
	\arrow["s"', from=1-1, to=2-1]
	\arrow["t", from=1-2, to=2-2]
	\arrow["{\eta_3}"', from=2-1, to=2-2]
\end{tikzcd}\]
\end{definition}

\begin{lemma}[{\cite[\href{https://github.com/PHart3/H-Space-S7/blob/v1.0.0/agda-unimath/src/synthetic-homotopy-theory/compatible-pairs-of-maps-pushout-truncations-real-projective-plane-finite-seifert-type-2-3-4.lagda.md?plain=1\#L164}{equivalence with compatible pairs}]{AgdaForm}}]\label{lem:pairs}
The mapping $\mleft(s,t\mright) \mapsto s\circ \iota$ defines an equivalence from compatible pairs to functions $\mleft(S^3\mright)^n \to S^3$.
\end{lemma}
\begin{proof}[Proof sketch]
Let $F \coloneqq \mleft(S^3\mright)^n$ and let $Y_m(Z) \coloneqq \mleft(W_m\to Z\mright)$ for all types $Z$. The type of compatible pairs is the pullback
\[
\begin{tikzcd}[row sep=large]
	{Y_2(S^3)\times_{Y_2(T_3)}Y_3(T_3)} & {Y_3(T_3)} \\
	{Y_2(S^3)} & {Y_2(T_3)}
	\arrow[from=1-1, to=1-2]
	\arrow[from=1-1, to=2-1]
	\arrow["\lrcorner"{anchor=center, pos=0.25, xshift=1em}, draw=none, from=1-1, to=2-1]
	\arrow["{\tau^{\ast}}", from=1-2, to=2-2]
	\arrow["{\mleft(\eta_3\mright)_{\ast}}"', from=2-1, to=2-2]
\end{tikzcd}
\]
As $Y_2$ preserves pullbacks, \cref{thm:fracture} yields the bottom pullback square:
\[
\begin{tikzcd}
	{Y_2(S^3)\times_{Y_2(T_3)}Y_3(T_3)} & {Y_3(T_3)} \\
	{Y_2(S^3)} & {Y_2(T_3)} \\
	{Y_2(T_2)} & {Y_2(T_6)}
	\arrow[from=1-1, to=1-2]
	\arrow[from=1-1, to=2-1]
	\arrow["\lrcorner"{anchor=center, pos=0.25, xshift=1em}, draw=none, from=1-1, to=2-1]
	\arrow[from=1-2, to=2-2]
	\arrow[from=2-1, to=2-2]
	\arrow[from=2-1, to=3-1]
	\arrow["\lrcorner"{anchor=center, pos=0.25, xshift=1em}, draw=none, from=2-1, to=3-1]
	\arrow[from=2-2, to=3-2]
	\arrow[from=3-1, to=3-2]
\end{tikzcd}
\]
So, by pullback pasting, the type of compatible pairs is equivalent to the pullback of the upper row in the following cospan map:
\[
\label{eq:cospanmap}
\begin{tikzcd}[column sep=large]
 Y_2(T_2) \arrow[r] \arrow[d,"\iota^{\ast}"'] &
 Y_2(T_6) \arrow[d,"\iota^{\ast}"] &
 Y_3(T_3) \arrow[l] \arrow[d,"\mleft(\tau\circ\iota\mright)^{\ast}"] \\
 \mleft(F\to T_2\mright) \arrow[r] & \mleft(F\to T_6\mright) & \mleft(F\to T_3\mright) \arrow[l]
\end{tikzcd}
\tag{$\Delta$}\]
\Cref{lem:indE} combined with \cref{lem:locallem} implies that the three vertical maps are equivalences.
Indeed, given a type $Z$, consider the type family $B_Z(v,x)\coloneqq \mleft(A_3(v)^n\to Z\mright)$ over $E_3$.
Currying yields $Y_m(Z)\simeq\prod_{p:E_m}\mleft(B_Z\mright)_m(p)$, and precomposition with $\mleft(\xi_{u_0} \circ \zeta\mright)^n$ yields $B_Z(e_3) \simeq \mleft(F \to Z \mright)$. Now, when $Z$ is $m$-local, so is any function type into it. Hence we have an equivalence $Y_m(T_k) \simeq \mleft(F \to T_k \mright)$ for each $k =2,3,6$. This equivalence is homotopic to $\iota^{\ast}$ when $m\equiv 2$ and to $\mleft(\tau\circ\iota\mright)^{\ast}$ when $m \equiv 3$, so the latter are also equivalences, as desired.

Therefore, the diagram~\eqref{eq:cospanmap} induces an equivalence of pullbacks
\[
 Y_2(T_2)\times_{Y_2(T_6)}Y_3(T_3)
 \ \simeq \ 
 \mleft(F\to T_2\mright)\times_{(F\to T_6)}\mleft(F\to T_3\mright)
\]
By \cref{thm:fracture} again, the right-hand type is equivalent to $F\to S^3$. One can check that the resulting composite $Y_2(S^3)\times_{Y_2(T_3)}Y_3(T_3) \xrightarrow{\simeq} \mleft(F\to S^3\mright)$ sends $\mleft(s,t\mright)$ to $s\circ\iota$.
\end{proof}

\begin{corollary}\label{cor:compare}
For all compatible pairs $\mleft(s,t\mright)$ and $\mleft(s',t'\mright)$, if $s\circ\iota \sim s'\circ\iota$, then $s \sim s'$.
\end{corollary}

\noindent Thus, to show that two functions $s, s' : W_2 \to S^3$ from compatible pairs agree on all of $W_2$, we just need to check that they agree on the fiber over $e_2 \equiv \mleft(u_0,\zeta(1)\mright)$.

\begin{theorem}\label{thm:assoc}
We have a difference operation on $\mleft(S^3,1\mright)$.
\end{theorem}
\begin{proof}
Setting the arity $n$ to $1$, \cref{lem:pairs} yields a compatible pair $\mleft(s,t\mright)$ with $s\circ\iota \sim \idf_{S^3}$. We define the difference operation $D : S^3 \to S^3 \to S^3$~\cite[\href{https://github.com/PHart3/H-Space-S7/blob/v1.0.0/agda-unimath/src/synthetic-homotopy-theory/difference-operation-3-sphere.lagda.md?plain=1\#L113}{difference operation}]{AgdaForm} by 
\[
D(x,y) \coloneqq s\mleft(\mleft(u_0,\zeta(x)\mright),\zeta(y)\mright)
\] where $u_0$ and $\zeta$ are as in \cref{thm:families}. For convenience, write $s_u(x,y)$ for $s\mleft(\mleft(u,x\mright),y\mright)$ and $t_v(x,y)$ for $t\mleft(\mleft(v,x\mright),y\mright)$. Since $\mleft(s,t\mright)$ is a compatible pair, we have a path \[
j_u(x,y) : \eta_3\mleft(s_u(x,y)\mright) = t_{\rho(u)}\mleft(\xi_u(x),\xi_u(y)\mright)
\] for all $u : Q_2$ and $x,y : A_2(u)$. Next, we verify that the three laws from \cref{def:diffop} hold.
 
For the first law~\cite[\href{https://github.com/PHart3/H-Space-S7/blob/v1.0.0/agda-unimath/src/synthetic-homotopy-theory/difference-operation-3-sphere.lagda.md?plain=1\#L130}{first law}]{AgdaForm}, simply note that $\iota(y) \equiv \mleft(\mleft(u_0,\zeta(1)\mright),\zeta(y)\mright)$ for all $y : S^3$, so $D(1,y) = s(\iota(y)) = y$.

For the second law~\cite[\href{https://github.com/PHart3/H-Space-S7/blob/v1.0.0/agda-unimath/src/synthetic-homotopy-theory/difference-operation-3-sphere.lagda.md?plain=1\#L185}{second law}]{AgdaForm}, define $m :  E_2 \to S^3$ by $m(u,x) \coloneqq s_u(x,x)$ and  $m' : E_3 \to T_3$ by $m'(v,x) \coloneqq t_v(x,x)$.
At $n \equiv 0$, these form a compatible pair by the paths $j_u(x,x)$. The functions $\const_1 : E_2 \to S^3$ and $\const_{\eta_3(1)} : E_3 \to T_3$ also form a compatible pair, trivially. Since $m(e_2) \equiv D(1,1) = 1$ by the first law, \cref{cor:compare} implies that $s_u(x,x) = 1$ for all $\mleft(u,x\mright) : E_2$. Applying this homotopy to  $\mleft(u_0,\zeta(x)\mright)$ yields $D(x,x) = 1$ for all $x : S^3$.

For the third law~\cite[\href{https://github.com/PHart3/H-Space-S7/blob/v1.0.0/agda-unimath/src/synthetic-homotopy-theory/third-law-difference-operation-3-sphere.lagda.md?plain=1\#L201}{third law}]{AgdaForm}, we first extend $D$ to $T_3$. By \cref{it:Tk}, we can apply \cref{lem:extend} twice to the function $S^3 \to S^3 \to T_3$ defined by $\mleft(x,y\mright) \mapsto \eta_3\mleft(D(x,y)\mright)$ to get a function $D_3 : T_3 \to T_3 \to T_3$ along with a path
\[
k(x,y) : \eta_3\mleft(D(x,y)\mright)=D_3\mleft(\eta_3(x),\eta_3(y)\mright)
\] for all $x,y : S^3$.

Now, consider the functions
\begin{alignat*}{2}
& W_2\to S^3 & \qquad & \mleft(\mleft(u,x\mright),y,z\mright) \mapsto D\mleft(s_u(x,y),s_u(x,z)\mright) \\
& W_3\to T_3 && \mleft(\mleft(v,x\mright),y,z\mright) \mapsto D_3\mleft(t_v(x,y),t_v(x,z)\mright)
\end{alignat*}
At $n \equiv 2$, these form a compatible pair because for all $u : Q_2$ and $x, y, z : A_2(u)$,
\begin{align*}
& \eta_3\mleft(D\mleft(s_u(x,y),s_u(x,z)\mright)\mright)
\\ = \ & D_3\mleft(\eta_3\mleft(s_u(x,y)\mright),\eta_3\mleft(s_u(x,z)\mright)\mright) \tag{\textit{by $k$}}
\\ = \ & D_3\mleft(t_{\rho(u)}\mleft(\xi_u(x),\xi_u(y)\mright),t_{\rho(u)}\mleft(\xi_u(x),\xi_u(z)\mright)\mright)  \tag{\textit{by $j$}}
\end{align*}
In addition, consider the functions
\begin{alignat*}{2}
& W_2\to S^3 & \qquad & \mleft(\mleft(u,x\mright),y,z\mright) \mapsto s_u(y,z) \\
& W_3\to T_3 && \mleft(\mleft(v,x\mright),y,z\mright) \mapsto t_v(y,z)
\end{alignat*}
These form a compatible pair by the paths $j_u(y,z)$.

By \cref{cor:compare}, it suffices to prove that the first functions in these two compatible pairs---call them $f_1$ and $f_2$, respectively---agree on the fiber over $e_2$. For all $y,z : S^3$, we have that $\iota(y,z)\equiv \mleft(\mleft(u_0,\zeta(1)\mright),\zeta(y),\zeta(z)\mright)$. Thus, $f_1(\iota(y,z)) \equiv D\mleft(D(1,y),D(1,z)\mright)$, and $f_2(\iota(y,z)) \equiv  D(y,z)$. These values are equal by the first law.
\end{proof}

\begin{corollary}[{\cite[\href{https://github.com/PHart3/H-Space-S7/blob/v1.0.0/agda-unimath/src/synthetic-homotopy-theory/associative-multiplication-3-sphere.lagda.md}{associative $H$-space on $S^3$}]{AgdaForm}}]
The pointed type $\mleft(S^3, 1\mright)$ has an associative $H$-space structure.
\end{corollary} 

\section{Conclusion}

Working in homotopy type theory, we presented a mechanized $H$-space on $S^7$. We explained how we steered Astra-6.3 to discover the key ingredient---an associative $H$-space on $S^3$---and how we steered Fable-5.2 to formalize the entire $H$-space on $S^7$ in agda-unimath. Notably, the $H$-space on $S^3$ sidestepped the complexity of a full delooping, thereby facilitating its mechanization in agda-unimath.

\hypersetup{urlcolor=black}
\printbibliography[title={References}]

\end{document}